\documentclass[prl,aps,a4paper,twocolumn,superscriptaddress,nofootinbib]{revtex4-2}

\usepackage[T1]{fontenc}
\usepackage[utf8]{inputenc}
\usepackage{amssymb}
\usepackage{amsmath}
\usepackage{graphicx}
\usepackage{bbm}
\usepackage{psfrag}
\usepackage{hyperref}
\usepackage[normalem]{ulem}

\usepackage{xcolor}
\hypersetup{
    colorlinks=true,
    citecolor=blue,
    linkcolor=blue,
    filecolor=magenta,
    urlcolor=blue}
\definecolor{ccqqqq}{rgb}{1,0,0}
\definecolor{uuuuuu}{rgb}{0.26666666666666666,0.26666666666666666,0.26666666666666666}
\definecolor{qqwwzz}{rgb}{0,0,1}
\usepackage{float}

\newcommand{\jdb}[1]{\textcolor{blue}{ [[#1 -- Jan]]}}
\newcommand{\no}[1]{\textcolor{violet}{[[#1 -- Niels]]}}
\newcommand{\sv}[1]{\textcolor{magenta}{\bf [[#1 -- Stefan]]}}
\newcommand{\jh}[1]{\textcolor{purple}{\bf [[#1 -- Jelle]]}}

\newcommand{\beq}{\begin{equation}}
\newcommand{\eeq}{\end{equation}}
\newcommand{\bea}{\begin{eqnarray}}
\newcommand{\eea}{\end{eqnarray}}
\newcommand{\bit}{\begin{itemize}}
\newcommand{\eit}{\end{itemize}}

\def\red{\textcolor[rgb]{0.98,0.00,0.00}}

\usepackage{geometry}
\newgeometry{includefoot,left=2cm,right=2cm,bottom=1cm,top=2cm}

\newif\ifprlchanges
\prlchangestrue
\definecolor{prlRemoval}{rgb}{0.78,0.04,0.04}
\definecolor{prlAddition}{rgb}{0.02,0.17,0.72}
\long\def\prlremove#1{\ifprlchanges{\color{prlRemoval}\hypersetup{citecolor=prlRemoval,linkcolor=prlRemoval}#1}\ifmmode\,\else\space\fi\fi}

\newif\ifprlcollaborators
\prlcollaboratorsfalse
\ifprlcollaborators\else
\renewcommand{\jh}[1]{}
\renewcommand{\jdb}[1]{}
\renewcommand{\no}[1]{}
\renewcommand{\sv}[1]{}
\renewcommand{\red}[1]{}
\fi

\begin{document}

\author{Jan de Boer}\email{j.deboer@uva.nl}

\affiliation{\it Institute for Theoretical Physics, University of Amsterdam,\\
PO Box 94485, 1090 GL Amsterdam, The Netherlands}

\author{Jelle Hartong}\email{Jelle.Hartong@ed.ac.uk}

\affiliation{\it School of Mathematics and Maxwell Institute for Mathematical Sciences, \\
	University of Edinburgh, Peter Guthrie Tait Road, Edinburgh EH9 3FD, UK}

\author{Niels A. Obers}\email{obers@nbi.ku.dk}

\affiliation{Center of Gravity, The Niels Bohr Institute, Copenhagen University, \\
	Blegdamsvej 17, DK-2100 Copenhagen Ø, Denmark}
\affiliation{Nordita, KTH Royal Institute of Technology and Stockholm University,
Hannes Alfv\'{e}ns v\"{a}g 12, SE-106 91 Stockholm, Sweden}

\author{Stefan Vandoren}\email{S.J.G.Vandoren@uu.nl}
	
\affiliation{Institute for Theoretical Physics, Utrecht University,\\
	 Princetonplein 5, 3584 CE Utrecht, The Netherlands}

\title{Celestial Carroll Theory}
\begin{abstract}

We propose a Carrollian Lagrangian description of perturbative gravitational scattering. The theory is defined on a Carrollian manifold that is obtained by antipodally identifying past and future null infinity. Goldstone fields for supertranslations and superrotations organize the soft sector, while an interaction functional encodes hard scattering. We identify conditions on this functional that yield the tree-level soft graviton theorems as BMS Ward identities, and describe an infrared extension incorporating the universal IR divergences, Coulomb phase, and logarithmic soft theorem.


\end{abstract}

\maketitle

\noindent \emph{1. Introduction} 

The success of the AdS/CFT correspondence~\cite{Maldacena:1997re,Gubser:1998bc,Witten:1998qj} has led to a lot of effort in finding similar correspondences for other spacetimes. In AdS/CFT, the CFT lives at the asymptotic boundary, and the conformal symmetries agree with the asymptotic symmetry group of AdS. 
In flat space, the Penrose boundary contains the union of past and future null infinity. On the other hand the S-matrix is invariant under the diagonal BMS group  \cite{Bondi:1962px,Sachs:1962wk}.  We propose that a natural manifold for the dual theory is obtained by suitably identifying 
$\mathcal{I}_-$ and $\mathcal{I}_+$ which leads to a single Carroll manifold on which the diagonal BMS transformations act naturally.
There is a large body of literature \cite{Pasterski:2021raf} that studies properties of candidate dual theories, which either live in two (celestial CFT)~\cite{deBoer:2003vf,Pasterski:2016qvg,Pasterski:2017kqt} or three (Carrollian theory) dimensions~\cite{Bagchi:2010zz,Donnay:2022aba,Bagchi:2022emh,Donnay:2022wvx,Ecker:2026BMSCommutators}. There are important differences with AdS/CFT: the boundary of flat space is null, the natural observables are S-matrix elements, and the two null boundaries are somehow connected at spacelike infinity~\cite{Capone:2022gme}. So far, 
no complete picture has emerged, 
and a complete set of bootstrap conditions for a putative dual has not been found. 

In this paper, we focus on the 3d Carrollian description\footnote{The geometric structure of null infinity is Carrollian, and the conformal Carrollian group is the extended BMS group, hence the name Carrollian~\cite{Duval:2014uva,Barnich:2009se}.}. The main goal is to explore structural properties of a hypothetical 3d Carrollian theory with a Lagrangian formulation with the property that its correlation functions compute S-matrix elements~\cite{Kraus:2024gso,Jain:2023fxc,Isen:2026xoc}. This might appear to be a rather peculiar idea, as such an action will be necessarily non-local \cite{Cotler:2025npu}, and the consistency conditions on the S-matrix such as factorization and unitarity do not straightforwardly translate into simple properties of the Carrollian Lagrangian. Moreover, we will only work perturbatively. 
We will nevertheless find several interesting structures. We are naturally led to consider 
fields on past and future
null infinity described on a common three-dimensional
Carrollian manifold, 
and to introduce Goldstone fields for supertranslations and superrotations. 
The kinetic terms are local, while the
IR and corner terms appear local but involve integrated soft data and
endpoint fields. The Goldstone field equations relate
the soft modes to the BMS charges of the theory, allowing us to derive
soft theorems~\cite{Donnay:2022wvx,Ruzziconi:2024kzo} and identify constraints on
the interactions.
The action contains a soft effective action for both supertranslations and superrotations~\cite{Nguyen:2020hot,Nguyen:2021ydb,Kapec:2021eug}. We find some consistency conditions for the interactions in the theory, but these by no means determine the full set of interactions - not surprisingly, as it is unlikely that BMS symmetry would single out a unique 4d theory. 
A crude analogue of our action in AdS/CFT would be an effective action which only generates stress-tensor correlation functions. Such an action can in principle be obtained by introducing the stress tensor as a composite variable and integrating out the original CFT fields.
From this point of view, it would be interesting if the types of actions we construct could be obtained by integrating out degrees of freedom from a different, possibly simpler and UV-complete theory. 
Besides being a starting point for such an exploration, our action can also serve as a benchmark theory to compare to other candidate theories, for example those obtained by taking flat space limits of AdS/CFT~\cite{Bagchi:2023fbj,Alday:2024yyj,Kraus:2024gso}. 

\vspace{10pt}

\noindent \emph{2. The action}

The basic fields of the theory will be denoted by $\sigma_{\pm}$ and $\bar{\sigma}_{\pm}$. These correspond to the $zz$ and $\bar{z}\bar{z}$ components of the shear~\cite{Ashtekar:1981bq,He:2014laa,Kapec:2014opa}, the latter denoted by a bar. The fields $\sigma_+$ and $\bar{\sigma}_+$ correspond to the shear on $\mathcal{I}_+$, $\sigma_-$ and $\bar{\sigma}_-$ to the shear on $\mathcal{I}_-$. S-matrix elements only involve positive frequency modes of $\sigma_+,\bar{\sigma}_+$ and negative frequency modes of $\sigma_-,\bar{\sigma}_-$, but we will retain all frequencies in the fields in the action. 
We will use coordinates $z,\bar{z}$ to describe points on the $S^2$ at $\mathcal{I}_+$ (which we will mostly model as conformal to the complex plane) and the corresponding antipodal point on $\mathcal{I}_-$~\cite{Strominger:2013jfa,He:2014laa,Capone:2022gme}. The variable $u$ will denote both retarded time on $\mathcal{I}_+$ and advanced time on $\mathcal{I}_-$. The identification of advanced time with retarded time will be such that the free two-point function reproduces the identity S-matrix.



Our goal is to find an action which is invariant under supertranslations and superrotations, and whose correlation functions reproduce the S-matrix. The action will be formulated as a 3d Carrollian theory with variables $u,z,\bar{z}$ where all the transformations act purely geometrically. The shear $\sigma_{\pm}$ transforms as~\cite{Barnich:2010eb,Kapec:2014opa} 
$$
	\delta\sigma_{\pm}=\Big(f\partial_u+b\partial +\bar{b} \bar{\partial} +\frac{3}{2}(\partial b)-\frac{1}{2}\bar{\partial} \bar{b}\Big)\sigma_{\pm} \mp 2 \partial^2 f\, ,
$$
with $f=a+\frac{u}{2}(\partial b+\bar\partial\bar b)$, $a(z,\bar{z})$ an arbitrary function of $z,\bar{z}$ and $b$ and $\bar{b}$ functions of $z$ and $\bar{z}$ respectively. The transformation rule for $\bar{\sigma}$ is the same but with $z\leftrightarrow \bar{z}$. The function $a$ parametrizes supertranslations, the functions $b,\bar{b}$ superrotations. In general, superrotation transformation rules are determined by  weights $(h,\bar h)$ which determine conformal weight and helicities $(\Delta,J)=(h +\bar h, \pm(h- \bar h))$ at $\mathcal{I}_\pm$. For $\sigma_\pm$ we have $(h,\bar h)=(\frac{3}{2},-\frac{1}{2})$.

The first terms of the action we write down are
\begin{equation} 
S_1=\frac{1}{\kappa^2} \int du d^2 z (\sigma_+ \overleftrightarrow{\partial_u} \bar{\sigma}_- + \bar{\sigma}_+ \overleftrightarrow{\partial_u} \sigma_-)
\end{equation}
with Fourier mode normalizations chosen to reproduce the one-in/one-out amplitude for each helicity in the conventions of \cite{He:2014laa,Kapec:2014opa}. Here, $\kappa^2=32\pi G$ and $\overleftrightarrow{\partial_u} = \overrightarrow{\partial_u} - \overleftarrow{\partial_u}$.
This action is invariant under the symmetries if we (i) are free to do partial integrations ignoring boundary terms and (ii) ignore the inhomogeneous contributions to transformation rules. Regarding (i), partial integration is clearly problematic as the transformation rules imply that $\sigma$ will in general grow linearly at large $u$. We can cure both (i) and (ii) simultaneously by introducing Goldstone fields $C$, $T$ and $\bar{T}$ and by replacing
\begin{align*}
	\sigma_{\pm} &\rightarrow \Sigma_{\pm} \equiv \sigma_{\pm} \pm (2 \partial^2 +T)C \pm u T    \\
	\bar{\sigma}_{\pm} &\rightarrow \bar{\Sigma}_{\pm} \equiv \bar{\sigma}_{\pm} \pm (2 \bar{\partial}^2 +\bar{T})C \pm u \bar{T} .
\end{align*}
One can check that $\Sigma$ transforms just like $\sigma$, but without the inhomogeneous terms, if $C,T,\bar{T}$ do not depend on $u$ and transform as $\delta C  = a + \delta_{-\frac{1}{2},-\frac{1}{2}} C$ and $\delta T = \partial^3 b +\delta_{2,0}T$ (and similarly for $\bar{T}$). Here, $\delta_{h,\bar h} \equiv b\partial + \bar{b}\bar{\partial} + h (\partial b) + \bar h (\bar{\partial} \bar{b})$. Thus $T$ transforms as a projective connection, formally like a 2d stress tensor with $c=12$. We can consistently impose $\bar\partial T=0$ and its complex conjugate~\cite{Compere:2018ylh,Nguyen:2022zgs}. 
We are therefore led to the improved action
 \begin{align*} 
 	S_2=& \frac{1}{\kappa^2}\int du  d^2 z (\Sigma_+ \overleftrightarrow{\partial_u} \bar{\Sigma}_- + \bar{\Sigma}_+ \overleftrightarrow{\partial_u} \Sigma_-) \\
 	+& \int du d^2 z ( A\partial_u C + X\partial_u T + \bar{X} \partial_u \bar{T} + Y \bar{\partial} T + 
 	\bar{Y} \partial \bar{T} )\ ,
 \end{align*}
where we introduced Lagrange multipliers $A,X,\bar{X},Y,\bar{Y}$ to restrict the coordinate dependence of the Goldstone fields. In this way, we restrict the Goldstone fields to the smallest possible set while still able to absorb the transformation parameters. 
The multipliers $A,X,\bar X$ impose
$\partial_uC=\partial_uT=\partial_u\bar T=0$.
The optional $Y,\bar Y$ terms impose
$\bar\partial T=\partial\bar T=0$ and are omitted
in the tree-level soft calculation.


\jh{The on shell variation of this action is zero. This is not what happens in the soft action for the supertranslation field $C$ that was written down by Prahar et al. and later by Temple et al. }

The equations of motion for the shear components become
\begin{equation}
    \partial_u \sigma_\pm\pm T=0\ ,\qquad \partial_u\bar\sigma_\pm\pm \bar T=0\ ,
\end{equation}
and the news $\partial_u\Sigma$ vanishes on shell in this simple model without hard modes. This can also be seen from the on-shell vanishing of the radiation Newman-Penrose scalars $\Psi_4=-\partial_u^2\sigma=0$ and, using the holomorphic constraint on $T$, $\Psi_3=-\bar\partial\partial_u\sigma=0$.

Since $\Sigma$ transforms homogeneously, we can consistently impose as boundary condition that it becomes $u$-independent as $u\rightarrow\pm\infty$. More precisely, we will demand that $\Sigma_\pm,\bar\Sigma_\pm$ and $C$ approach possibly different constants as $u\rightarrow\pm\infty$, with subleading terms behaving as $|u|^{-1-\epsilon}$ for some $\epsilon>0$. For $T,\bar{T}$ we require (due to the presence of $uT$ terms) that the subleading terms decay as $|u|^{-2-\epsilon}$. At tree level these fall-offs will be sufficient; the logarithmic sector will require $1/u$ tails. 

\jh{You can have tail terms without loops, no?}

In addition, we impose three conditions on $\Sigma$: (i) At timelike past and future infinity we choose the boundary conditions
$\Sigma_{+}(u\rightarrow +\infty)=\bar{\Sigma}_{+}(u\rightarrow +\infty)=
\Sigma_{-}(u\rightarrow -\infty)=\bar{\Sigma}_{-}(u\rightarrow -\infty)
= 0$ \jh{this kills all the memory}; (ii) We will impose the usual anti-podal matching 
$\Sigma_{+}(u= -\infty)+ \Sigma_{-}(u= +\infty)=0$ and similarly for $\bar{\Sigma}$; (iii) Using $\partial_uT=\partial_u\bar T=0$, we impose the electric restriction $(\bar\partial^2+\bar T/2)\int du\,\partial_u\Sigma_\pm=(\partial^2+T/2)\int du\,\partial_u\bar\Sigma_\pm$, which restricts magnetic-parity memory \cite{He:2014laa,Godazgar:2018qpq,Kol:2019nkc}.

We can now compute the charges associated to supertranslations and superrotations. For supertranslations we find 
\begin{equation}
	Q_a = \int d^2 z \,a A\ ,
\end{equation}
which is conserved and generates the correct transformation rules up to equation of motion symmetries.
One might have expected many more terms, but these do not appear, by analogy with the observation that the time translation generator of $\int dt p\dot{q}$, i.e. the Hamiltonian, is identically zero. For superrotations we find
\begin{align*}
	Q_b = \int d^2 z b(&\frac{1}{\kappa^2} \partial \Sigma_+ \bar{\Sigma}_- +\frac{3}{\kappa^2}
\Sigma_+ \partial \bar{\Sigma}_- 
- \frac{3}{\kappa^2} \partial \bar{\Sigma}_+ \Sigma_-  \\
&-\frac{1}{\kappa^2} \bar{\Sigma}_+ \partial \Sigma_- 
  +  \frac{1}{2} \partial A C +
\frac{3}{2} A \partial C  \\
&- 2 \partial X T - X \partial T + \bar{X} \partial \bar{T} - \partial^3 X
	)\ ,
\end{align*}
with a similar charge for $\bar{b}$. For the classical brackets (denoted by square brackets), one finds
   $ [Q_b,Q_a]=Q_{\tilde a}$ with $\tilde a=ba'-\frac{1}{2}b'a$,
whereas for the bracket of two superrotations, one has 
   $ [Q_{b_1},Q_{b_2}]=Q_{\tilde b}$ with $\tilde b=b_1\partial b_2 - b_2\partial b_1$,
and similarly for barred variables. The charges realize the centerless extended BMS${}_4$ algebra \cite{Barnich:2009se,Donnay:2021BMSFlux}.

 \vspace{10pt}
\noindent \emph{3. Tree Soft Theorems}

The action $S_2$ gives the one-in/one-out two-point function and its disconnected products. To get the full S-matrix, we will need to add higher order terms to $S_2$ which are in general non-local functionals of $\sigma,\bar{\sigma}$. We will denote these terms by $S_H$ as they contain information about all the hard scattering processes. We will assume that $S_H$ is separately invariant under supertranslations and superrotations, and for the time being that it depends only on the shear $\sigma$. At tree level we do not include the infrared logarithms discussed below. $S_H$ will yield additional contributions to the corresponding charges, so that e.g. $Q_a = \int d^2 z a A  + Q_a^H \equiv Q_a^S + Q_a^H$. We assume that BMS invariance is implemented by the usual Ward identities in connected correlators. Consider the insertion of an outgoing $zz$-helicity soft graviton. In the soft limit there will be a $1/\omega$ pole in frequency space, and to isolate the term multiplying that pole we insert $\lim_{\omega\downarrow 0} \omega\sigma_+(\omega)$ 
in a correlator. Due to possible constant and linear terms in $u$ in $\sigma$, $\sigma$ will have $\delta(\omega)$ and $\delta'(\omega)$ contributions in frequency space which makes the limit somewhat tricky. Using the $A,X,\bar X$ field equations, $\sigma$ and $\Sigma$
agree at nonzero frequency. The leading soft mode is described
by the memory
$\Delta\Sigma_+=\int du\,\partial_u\Sigma_+
=\Sigma_+(+\infty)-\Sigma_+(-\infty)$,
with the graviton mode normalization given below.


To relate this to the supertranslation charge, we need to use the $C$-field equations (varying $C$ while keeping $\sigma$ fixed). Because we imposed $\Sigma_+(\infty)=0$ we cannot vary the constant mode in $C$ if we want to keep $\sigma$ fixed and maintain this boundary condition. We can however do arbitrary variations of $C$ with compact support in $u$. \jh{I don't understand this. I worked out the boundary conditions in my notes, following the literature and $\Sigma_+(\infty)$ is nonzero and related to the memory. By the way, do you mean compact support in $u$?} This allows us to derive (putting $T=\bar{T}=0$ for now) the following equation integrated against a test function with compact support 
\begin{equation} 
\partial_u A = \frac{4}{\kappa^2} ( \partial^2 \partial_u \bar{\Sigma}_- +  \bar{\partial}^2 \partial_u \Sigma_+ +  \bar{\partial}^2 \partial_u \Sigma_- +  \partial^2 \partial_u \bar{\Sigma}_+) \, .
\end{equation}
When integrated over a large $u$-interval, this equation yields 
\begin{equation} 
\Delta A = \frac{4}{\kappa^2} ( \partial^2 \Delta \bar{\Sigma}_- +  \bar{\partial}^2 \Delta \Sigma_+ +  \bar{\partial}^2 \Delta \Sigma_- +  \partial^2 \Delta \bar{\Sigma}_+ )\, .
\end{equation}
where $\Delta$ denotes the finite difference between the endpoints of the large $u$-interval. In the limit where the interval is taken to infinity, we can use the electric condition and the anti-podal matching condition to reduce this equation to $\Delta A = \frac{16}{\kappa^2} \bar{\partial}^2 \Delta \Sigma_+ $. If we integrate the left and right-hand side against $a_0\equiv \frac{\bar{z}-\bar{z}_0}{z-z_0}$ we obtain $\Delta \int d^2 z\, a_0 A = \frac{16\pi}{\kappa^2} \Delta \Sigma_+ (z_0) $. In our conventions, $\Delta \Sigma_+ (z_0)$ equals $\frac{\kappa}{8\pi} \lim_{\omega \downarrow 0} \omega(
a_+^{\rm out}(\omega) + a_-^{{\rm out}\dagger}(\omega))$, and since insertions of $a_-^{{\rm out}\dagger}$ lead to a vanishing S-matrix, we obtain $ \lim_{\omega \downarrow 0} \omega a_+^{\rm out}(\omega)  = \frac{\kappa}{2}\Delta \int d^2 z\, a_0 A $. The rest of the argument follows the literature \cite{Strominger:2013jfa,He:2014laa}. 
By conservation of the total charge, the integrated
divergence of the soft charge equals minus that of the
hard charge. We then use the identity
 $\partial_{\mu} \langle \cdots J^{\mu} \cdots \rangle = \langle \cdots \partial_{\mu} J^{\mu} \cdots \rangle +{\rm contact \,\, terms}$ for time-ordered correlators, together with $[Q^H_{a_0},a_+^{\rm out}(\omega)]=-\omega a_0 a_+^{\rm out}(\omega)$ and similarly for $a_-^{{\rm in}\dagger}$. This leads to the standard leading soft theorem~\cite{Weinberg:1965nx}
\begin{equation}
    \lim_{\omega \downarrow 0} \omega {\cal M}_{n+1,+}(\omega,z_0) = -\frac{\kappa}{2} \sum_i \eta_i \omega_i \frac{\bar{z_i}-\bar{z}_0}{z_i-z_0} {\cal M}_n 
    \, .
\end{equation}
Here, $\eta_i=\pm 1$ for out/ingoing particles in the $n$-point scattering amplitude ${\cal M}_n$.


The above derivation assumed $T=\bar T=0$. For holomorphic $T$ and antiholomorphic $\bar T$, one can locally choose coordinates $w,\bar w$ with $T=\{w,z\}$ and $\bar T=\{\bar w,\bar z\}$, where $\{,\}$ is the Schwarzian derivative. The corresponding change of coordinates acts on $u$ and on the shear components as well as on $z,\bar z$~\cite{Compere:2018ylh,Nguyen:2022zgs}.

For the subleading soft theorem~\cite{Gross:1968in,Cachazo:2014fwa,Kapec:2014opa} we put $C=T=\bar T=0$ and omit the optional $Y,\bar Y$ terms. Write $F=\sigma_++\sigma_-$, $U_\pm=\int du\,u\partial_u\Sigma_\pm$, and $U=U_++U_-$, with conjugate definitions for $\bar U$. We define this through a symmetric limit of the endpoint values of $u$, for which the matching conditions and falloffs imply $[uF]_{-R}^{R}\rightarrow0$. If $S_H$ only depends on the $\sigma$'s, the $T$-field equation yields for the soft part (the $\partial^3 X$ term) of the superrotation charge
\begin{equation}
 \Delta X=\frac{2}{\kappa^2}\bar U,\qquad
 \Delta Q_b^S=-\frac{2}{\kappa^2}\int d^2z\,b\partial^3\bar U.
 \label{eq:prl-naive-subleading-charge}
\end{equation}
With the normalizations we have been using, this is one half of the standard soft charge \cite{Kapec:2014opa}. 
We additionally require equality of the incoming and outgoing
first-moment insertions in connected hard correlators,
$\langle(U_+-U_-){\cal O}_H\rangle_c=0$.
We impose this soft consequence of tree-level crossing, using the mode conventions above~\cite{Kapec:2014opa}. We can now 
repeat the arguments for the leading soft theorem for the conjugate charge
with $\bar b=(\bar z-\bar z_0)^2/(z-z_0)$, which obeys
$\bar\partial^3\bar b=2\pi\delta^{(2)}(z-z_0)$.
%
%
We find for an outgoing $zz$-helicity graviton
\begin{equation}
 \lim_{\omega\downarrow0}(1+\omega\partial_\omega)
 {\cal M}_{n+1,+}=2S^{(1)}_+{\cal M}_n,
 \label{eq:prl-naive-subleading-theorem}
\end{equation}
where $S^{(1)}_+$ is the usual subleading soft operator 
\begin{equation}
 S^{(1)}_+
 =\frac{\kappa}{2}\sum_i
 \frac{\bar z_i-\bar z_0}{z_i-z_0}
 \left[
 (\bar z_i-\bar z_0)\partial_{\bar z_i}
 -\omega_i\partial_{\omega_i}-s_i
 \right],
\end{equation}
where $s_i=h_i-\bar h_i$ is the spin of the hard field,
equal to $+2$ for $\sigma$ and $-2$ for $\bar\sigma$ \cite{Cachazo:2014fwa,Kapec:2014opa}.
The answer is too large by a factor of two.

In hindsight, there was no reason to assume that $S_H$ only depends on the shear. BMS invariance of the higher point vertices will in general require couplings to $C,T,\bar T$ as well. We therefore allow this dependence, while requiring $S_H|_{C=T=\bar T=0}$ to be Poincar\'e invariant, as this is a symmetry of the vacuum. We further postulate a somewhat ad hoc property of $S_H$, namely that $\langle\delta S_H\,{\cal O}_H\rangle_c=0$ for connected correlators of hard shear fields and the variations \red{this is really ad hoc indeed, is there some evidence for this? -SV}
\begin{align}
 \delta C&=c,\qquad \delta T=t,\qquad\delta\bar T=\bar t,\nonumber\\
 \delta\sigma_\pm&=\pm(u+C)t,\qquad
 \delta\bar\sigma_\pm=\pm(u+C)\bar t.
 \label{eq:prl-hard-soft-variations}
\end{align}
Here $c,t,\bar t$ are independent of $u$ and ${\cal O}_H$ contains at least two hard insertions. We only need this condition at $C=T=\bar T=0$ for the following argument.

To see its effect, let $H_\pm=\delta S_H/\delta\sigma_\pm$ and $\mathcal T_H=(\delta S_H/\delta T(z))_{\sigma,\bar\sigma}$, where the latter derivative is the functional derivative with respect to a $u$-independent variation of $T$.  The shear field equations,  $H_+-H_-=-2\partial_u\bar F/\kappa^2$,  and the $t$-variation then imply that inside the correlator
\begin{equation}
 \mathcal T_H=-\int du\,u(H_+-H_-)
 =\frac{2}{\kappa^2}\bar U.
 \label{eq:prl-hard-soft-response}
\end{equation}
The full $T$-equation consequently gives
\begin{equation}
 \Delta X=\mathcal T_H+\frac{2}{\kappa^2}\bar U
 =\frac{4}{\kappa^2}\bar U,
 \label{eq:prl-completed-subleading-charge}
\end{equation}
which removes the factor of two in \eqref{eq:prl-naive-subleading-theorem}. All equalities involving $H_\pm$ or $\mathcal T_H$ are understood inside connected hard correlators. 
The $c$-variation similarly sets the $u$-integrated explicit
$C$-variation of $S_H$ to zero, so the leading soft theorem
is unchanged.

The transformations \eqref{eq:prl-hard-soft-variations} shift the two shears oppositely and leave $F$ unchanged. It is tempting to interpret this as transporting soft data from $\mathcal I_-$ to $\mathcal I_+$. These shifts generally change the boundary conditions; the postulate concerns $S_H$ inside connected hard correlators.


 \vspace{10pt}
\noindent \emph{4. Covariantization, diff $S^2$ and corner terms} 

In the derivation of the subleading soft theorem above, we put $C=T=\bar{T}=0$. Some useful building blocks for nonzero Goldstone fields follow from BMS covariance. For example, if $O_{h,\bar{h}}$ is a BMS primary and transforms as $\delta O_{h,\bar{h}}=(f\partial_u +\delta_{h,\bar{h}})O_{h,\bar{h}}$, then $\partial_u O_{h,\bar{h}}$ will transform as a BMS primary with weights $(h+\frac{1}{2},\bar{h}+\frac{1}{2})$, whereas $(u+C) O_{h,\bar{h}}$ will transform as a BMS primary with weights $(h-\frac{1}{2},\bar{h}-\frac{1}{2})$. Moreover, for a $u$-independent primary of weights $(-\frac{1}{2},\bar h)$, the field $(\partial^2 +\frac{T}{2})O_{-\frac{1}{2},\bar{h}}$ will transform as a primary with weights $(\frac{3}{2},\bar h)$. The tree-level soft-theorem argument can in principle be extended to nonzero $C,T,\bar T$ by covariantizing the action
and the corresponding Ward identities.

A second issue we glossed over is that the vector field that we used in the subleading soft theorem with $\bar{b}=(\bar{z}-\bar{z}_0)^2/(z-z_0)$ is not anti-holomorphic. As discussed in \cite{Campiglia:2014yka,Campiglia:2015yka,Compere:2018ylh,Campiglia:2020qvc}, this can be addressed by extending superrotations to allow arbitrary vector fields, which yields a theory with a much larger global symmetry. Such an extension requires at least the following ingredients: (i) one needs to couple the theory to a non-trivial dynamical 2d metric $ds^2=(1-\mu\bar{\mu})^{-1} |dz + \mu d\bar{z}|^2$ parametrized by Beltrami differentials $\mu,\bar{\mu}$. The prefactor makes the area element independent of
$\mu,\bar\mu$. Diffeomorphisms are accompanied by a
rescaling of the metric that keeps this area element fixed. (ii) One needs to covariantize the theory with respect to this 2d metric. (iii) One needs to introduce new Lagrange multipliers which enforce $\partial_u \mu=\partial_u \bar{\mu}=0$, due to which $\mu$ and $\bar{\mu}$ become part of the phase space of our theory. (iv) If the $Y,\bar Y$ constraints are retained, we replace
$Y\bar\partial T$ by $Y R_T$, where
$R_T=(\bar\partial-\mu\partial-2(\partial\mu))T-\partial^3\mu$,
together with the complex-conjugate term. 
The constraint $R_T=0$ has the form of a Virasoro Ward
identity, with $\mu$ describing the deformation of the
two-dimensional metric, and is closely related to the
covariant Geroch constraint~\cite{Geroch:1977big,Nguyen:2022zgs,Hartong:2026bvh}.
We assume that the extended theory obeys Ward identities
for arbitrary angular vector fields, and that at vanishing
Goldstone and Beltrami fields its full charges give the
hard and soft insertions used above.
For a given hard action at vanishing Goldstone and Beltrami
fields, BMS covariance relates the linear couplings to
these fields to their higher-order extensions. We assume
that any remaining local freedom consists of terms
proportional to the constraints already imposed. Such
terms can be absorbed by shifting the Lagrange multipliers.
Under this assumption about the remaining local freedom,
the linear couplings determine the nonlinear bulk
completion up to these shifts. The corner terms
require separate consideration.

A third point concerns the zero modes (the $u$-independent
components) $C_0,T_0,\bar T_0$. If these modes are integrated
over, their field equations must be consistent with the
conditions on $S_H$ used above. We therefore include the
corner couplings
\begin{equation}
	S_{\rm corner}
	=-\frac{4}{\kappa^2}\int d^2z\,
	\left[C_0A_T+T_0\bar U+\bar T_0U\right],
\end{equation}
where $N=\int du\,\partial_uF$,
$U=\int du\,u\partial_uF$, and
$A_T=(\partial^2+T_0/2)\bar N+
(\bar\partial^2+\bar T_0/2)N$.
The supertranslation coupling is familiar from soft
effective actions~\cite{Nguyen:2021ydb,Kapec:2021eug}.

At $C=T=\bar T=0$, the zero-mode variations of
$S_{\rm corner}$ at fixed $\Sigma,\bar\Sigma$ cancel
those of $S_H$, which would otherwise constrain the
soft moments to vanish.
They leave the
field equations from compact variations and the bulk
charge expressions used above unchanged. The preceding
derivations therefore remain valid: they use these field
equations, conservation of $Q^S+Q^H$ in the interior,
and the hard-charge contact terms.

Alternatively, the soft theorems can be obtained directly
from a BMS change of variables in the full path integral.
Using BMS invariance of $S_2+S_H$, this gives
\[
0=\langle\delta{\cal O}_H\rangle_c
+i\langle\delta S_{\rm corner}\,{\cal O}_H\rangle_c .
\]
Still at $C=T=\bar T=0$, the compact field equations
imply $\delta S_{\rm corner}=-\Delta Q^S$ inside connected
hard correlators, for both supertranslations and
superrotations. The corner variation thus supplies
precisely the soft insertion, while
$\delta{\cal O}_H$ gives the standard hard-charge action.
The corner terms are therefore essential to this
alternative derivation of the tree-level soft theorems.

 \vspace{10pt}
\noindent \emph{5. The logarithmic soft theorem} 

We sketch an infrared sector and the conditions under which the same Ward-identity argument yields the logarithmic soft theorem~\cite{Sahoo:2018lxl,Agrawal:2023zea}. First, for $u\rightarrow \pm \infty$, we allow $\Sigma=a^\pm+\beta^\pm/u+O(|u|^{-1-\epsilon})$, $\epsilon>0$. 
Unequal early- and late-time tail coefficients give
$\log\omega$ terms in momentum space~\cite{Laddha:2018myi,Laddha:2018vbn,Saha:2019tub}. 
To couple the infrared fields to the hard energy distribution, we introduce the time-shifted fields
$$  \hat{\Sigma}_{\pm}(u,z) = \Sigma_{\pm}(u-C_{\pm}(z),z)
$$
with $C_{\pm} = C_0 \pm b_{\pm}\cdot q_{T_0}(z)$ where $b_{\pm}$ are two constant Lorentz vectors that will be integrated over, 
and $q_{T_0}(z)$ is a null vector whose components span
the translation modes in a local uniformizing frame
for $T_0,\bar T_0$.
It obeys $(\partial^2 + \frac{T_0}{2})q_{T_0}(z) = (\bar{\partial}^2 + \frac{\bar{T}_0}{2})q_{T_0}(z) =0$ and for $T_0=0$ it equals the usual $(1+|z|^2,z+\bar{z},-i(z-\bar{z}),1-|z|^2)$. 
In frequency space,
$\widetilde\Sigma_\pm=e^{-i\omega C_\pm}
\widetilde{\hat\Sigma}_\pm$.
In hard correlators these phases couple $C_0$ to the
difference between the outgoing and incoming energy
distributions, and $b_\pm$ to the respective total
four-momenta. We assume soft--hard factorization, with the hard
correlator expressed in the hatted fields and
independent of $C_0,b_\pm$.
The Gaussian below is evaluated at $T_0=\bar T_0=0$. 
The integrals defining $N$ and $U_\Lambda$ use the unhatted
$F=\Sigma_++\Sigma_-$ and the same coordinate $u$.
For unequal early- and late-time tail coefficients,
$U$ is logarithmically divergent.
In the
corner terms we use its finite replacement
$U_\Lambda=-\int du\,\log(\Lambda|u|)
\partial_u(u^2\partial_u F)$, which reduces to $U$ for the
tree-level fall-offs. The action also contains the infrared
contribution
$$
S_{\rm IR} = \frac{4iL}{\pi \kappa^2} \int d^2z\,N\bar{N} + \frac{8\pi}{\kappa^2 L} (b_+^2 + b_-^2)\, .
$$
Here, $L=\log(\Lambda/\mu_{\rm IR})$ and $\Lambda$ is the scale at which $S_H$ is defined, with $\mu_{\rm IR}$ the IR cutoff. The additional quadratic terms preserve BMS symmetry: $N\bar N$ has weights $(1,1)$, while $b_\pm^2$ is Lorentz invariant in the translation basis $q_{T_0}$. Explicit variations remain in the corner terms and are included in the Ward identities. The universal soft factor follows from this Gaussian, the $C_0A_T$ coupling and the phases of the external insertions. With the electric condition and a Lorentzian $i\epsilon$ prescription for the $b_\pm$ integrals, integrating $C_0$, $b_\pm$ and $N$ gives the usual massless IR factor, including the Coulomb phase~\cite{Weinberg:1965nx,Agrawal:2023zea,Choi:2026swo}. 
We omit the four modes of $C_0$ corresponding to ordinary
spacetime translations from this integral, since the hard
correlator already contains the momentum-conserving
delta function. The IR action involving $C_0$ and $N$ is identical to the one in \cite{Nguyen:2021ydb,Kapec:2021eug,Choi:2026dhz}. 

The $b_\pm$ integrals generate the Coulomb phase
\cite{Choi:2024ygx,Choi:2026swo}.
For fixed outgoing hard momenta, the stationary value
of $b_+$ reproduces the coefficient of the logarithmic
Coulombic shift of retarded time found
in~\cite{Choi:2026ExactIRTriangle}.
The $b_\pm$ also parametrize independent translations
at past and future null infinity; their possible
relation to independent supertranslations deserves
further study.

Under the assumptions below, the logarithmic theorem follows from the logarithmic part of
the full superrotation Ward identity~\cite{He:2017fsb,Donnay:2020lur,Pasterski:2022djr,Agrawal:2023zea}. As at tree level, the soft contribution is obtained from the $T,\bar T$ field equations, now including the infrared and corner terms. For the pure radiative $1/u$ tails, using $\widetilde F(\omega)=\int du\,e^{i\omega u}F(u)$, the finite integral is
\begin{equation}
\begin{gathered}
\mathcal B
=-\int_{\mathbb R}du\,\partial_u(u^2\partial_uF),
\qquad
\mathcal L_\omega\widetilde F=-\mathcal B,
\\
\mathcal L_\omega
=\lim_{\omega\downarrow0}
\omega\partial_\omega(1+\omega\partial_\omega).
\end{gathered}
\label{eq:log-soft-mode}
\end{equation}
The integral defining $\mathcal B$ extracts the difference
between the $1/u$ coefficients of $F$ at $u=+\infty$
and $u=-\infty$.
Integrals of this form enter the classical logarithmic
superrotation charges of~\cite{Choi:2026ExactIRTriangle}.

We use the same choice of $\bar b$, outgoing graviton mode
normalization, and crossing prescription as at tree level,
applying crossing to the infrared-subtracted correlators.
We apply the Ward
identity of the full superrotation charge, including the infrared
and corner contributions, and assume that the universal infrared
factor separates from hard correlators also when this charge is
inserted.

The Ward identity then contains two contributions fixed by the
infrared factor computed above. Adding the outgoing soft graviton
changes this factor; its term linear in $\omega$ multiplies the
leading soft pole. The hard superrotation generator also
differentiates the infrared factor of the hard particles. Their
difference fixes the coefficient of the infrared logarithm,
including the Coulomb contribution.

We work in the regime
$\mu_{\rm IR}\ll\omega\sim\Lambda\ll E_{\rm hard}$,
keeping the cutoffs fixed under BMS transformations. Superrotations include the
rescaling generated by
$\frac12(\partial b+\bar\partial\bar b)u\partial_u$.
In the variation of $U_\Lambda$, integration by parts
therefore also differentiates the weight
$\log(\Lambda|u|)$, giving
\[
\delta U_\Lambda
=\delta_{1,-1}U_\Lambda
-\frac12(\partial b+\bar\partial\bar b)\mathcal B .
\]
This additional term is included in the Ward identity.
Independence of the arbitrary separation scale $\Lambda$
requires cancellation between the contributions of
$S_H$, the infrared factor and the corner terms, using
$\partial_{\log\Lambda}U_\Lambda=\mathcal B$.
 We impose the additional condition that, after the known
infrared and corner contributions have been separated, the
remaining hard contribution to the full Ward identity contains
no $\log\omega$ term at $\Lambda\sim\omega$. Scale independence
then fixes the coefficient of $\log(\omega/\mu_{\rm IR})$.
Applying $\mathcal L_\omega$ to the full identity yields the
one-loop logarithmic soft theorem~\cite{Bern:2014oka,Sahoo:2018lxl,Krishna:2023fxg,Agrawal:2023zea}. The leading theorem is
unchanged since adding the soft graviton changes the infrared
factor only by $O(\omega L)$.

 \vspace{10pt}

\noindent \emph{6. Further remarks and conclusions} 

We have described various aspects of the structure of a hypothetical Carrollian theory whose field equations and BMS Ward identities reproduce the soft theorems. Interactions in the theory are necessarily non-local, and it would be interesting to explore their structure and physical constraints in more detail to initiate a suitable bootstrap program. To give an idea of the structure of $S_H$, tree-level vertices can be reconstructed from S-matrix elements after subtracting exchanges generated by lower-order vertices. The resulting non-local kernels are integrated against a product of $\Sigma$'s. These kernels typically involve some functions of $z_i-z_j$ and $\bar{z}_i-\bar{z}_j$, plus an integral over an auxiliary position variable $b_{\mu}$ of a function of $u_i+b_{\mu} q^{\mu}(z_i,\bar{z}_i)$, where the integral over $b_{\mu}$ imposes the momentum conserving delta-function~\cite{Nguyen:2023miw,Mason:2023mti}. BMS covariance then allows us to essentially determine the $C,T$-couplings in this interaction. 

The interpretation of the shear as part of the Carrollian
connection~\cite{Herfray:2020rvq,Herfray:2021qmp,
Hartong:2025jpp,Fiorucci:2025twa} could provide further
constraints on $S_H$ by relating graviton insertions, or shock wave backgrounds, 
to variations of the boundary geometry.
The integrability obstruction identified in the
Carrollian stress-tensor analysis
of~\cite{Ecker:2026BMSCommutators} does not arise
for our first-order action, which pairs independent
incoming and outgoing shears.
It is also worth pointing out that $T$ is {\it not} the celestial stress tensor - the latter is the operator appearing in the superrotation charge~\cite{Kapec:2016jld,Nguyen:2022zgs,Donnay:2020lur,Banerjee:2022wht}. With the known infrared corrections included, the celestial
stress tensor of perturbative Einstein gravity admits a
Virasoro algebra with vanishing central charge
\cite{Donnay:2020lur,Pasterski:2022djr,Banerjee:2022wht}.
We require the quantization of our action to reproduce
this algebra. Since the theory is non-local the question arises what notion of an energy-momentum tensor one can define and how such an object is related to the energy-momentum tensor that can be constructed at the future and past null infinity \cite{Hartong:2025jpp,Hartong:2026rbr}.

Only the positive-frequency parts of $\Sigma_+,\bar\Sigma_+$
and the negative-frequency parts of $\Sigma_-,\bar\Sigma_-$
enter the S-matrix. One could implement these restrictions
by inserting frequency projectors in the action.
In the presence of memory, the shears have $1/\omega$
poles, and the projected kinetic term develops a
logarithmic infrared divergence from
$\int_{\mu_{\rm IR}}^\Lambda d\omega/\omega$.
This divergence is bilinear in the incoming and outgoing
memories and has the structure of the mixed contribution
to $N\bar N$, suggesting a kinematical origin for this
part of the infrared action.

The infrared sector also contains the universal factors needed
for gravitational Faddeev--Kulish dressing~\cite{Kulish:1970ut,Ware:2013zja,Choi:2017ylo,Choi:2026swo}. The fields $C_0,N$ and $b_\pm$ generate the real infrared divergence and the
Coulomb phase carried by ordinary external operators.
With soft--hard factorization~\cite{Bousso:2017dny,Himwich:2020rro,Kapec:2021eug}, removing these factors defines
infrared-subtracted hard correlators. The time-shifted fields $\hat{\Sigma}_{\pm}$
provide a natural representation of the corresponding hard
operators. Identification with particular Faddeev--Kulish matrix elements also requires a choice of asymptotic coherent-state dressing.

Several other issues deserve further investigation. It would be interesting to compare our theory to the one of \cite{Opreij:2026bdx} which proposes a twistor-based Carrollian description
of Yang-Mills theory. This theory uses a partially complexified null infinity and is not supertranslation invariant, but it manages to sew tree-level diagrams using boundary data. If this latter structure could be incorporated in our theory, $S_H$ could possibly be substantially simplified. 

It is also tempting to generalize the action to larger symmetry groups, such as the $w_{1+\infty}$ algebra. We did check that our kinetic term is formally invariant under the homogeneous part of the algebra as presented in \cite{Donnay:2024qwq}, for hard wave packets supported away from zero frequency and with vanishing boundary terms, but did not work out the structure of (probably more complicated) Goldstone bosons. This could be especially relevant for a version of our theory which describes self-dual gravity, whose all-plus collinear amplitudes exhibit a perturbatively exact $w_{1+\infty}$ algebra \cite{Strominger:2021mtt,Ball:2021tmb}.


It would be interesting to understand whether the
doubled field content and first-order structure of our
action admit a Schwinger--Keldysh
interpretation~\cite{Schwinger:1960qe,Keldysh:1964ud}.
A related direction is to formulate memory and mixed
energy--memory correlators in this framework and
compare their BMS Ward identities with
those of~\cite{Herrmann:2026MemoryCorrelators}.
Other issues which deserve further attention are the
connection to soft effective actions
\cite{Nguyen:2020hot,Nguyen:2021ydb,Kapec:2021eug,
Choi:2026swo}, the interpretation of the tree-level
shift symmetry of $S_H$ and of the auxiliary $b_\pm$
vectors, and the connection to the on-shell boundary
effective action of~\cite{Upadhyay:2025ged}.
We hope to return to some of these issues in the future.

\begin{acknowledgments}
 {We would like to thank Sangmin Choi, Laura Donnay,
Ameya Kadhe, Prahar Mitra, Richard Myers, Andrea Puhm
and Romain Ruzziconi for useful discussions. We would
also like to thank the Simons Collaboration on Celestial
Holography for hospitality at various meetings and
conferences, and the participants for discussions and
inspiration that were instrumental in completing this
project.
 We acknowledge the use of ChatGPT (OpenAI) for assistance with literature searches, technical discussions, and the preparation
of this manuscript.
The work of JH was
supported by the Royal Society URF Renewal grant URF\textbackslash R\textbackslash 221038.
The work of N.O. is supported in part by VR project Grant 2021-04013 and the Center of Gravity, which is a Center of Excellence funded by the Danish National Research Foundation under grant No. 184.}
\end{acknowledgments}

\bibliography{bibliocarroll}
\bibliographystyle{apsrev4-1}

\end{document}